\documentclass[letterpaper]{article}
\usepackage{geometry}
\usepackage{setspace}

\usepackage{fontspec}
\usepackage{microtype}
\usepackage{polyglossia}
\setmainlanguage[variant=american]{english}

\usepackage[backend=biber, style=chem-acs, articletitle=true]{biblatex}
\usepackage{float}
\usepackage{comment}
\usepackage{graphicx}
\usepackage{booktabs}
\usepackage{siunitx}
\usepackage{chemformula}
\usepackage{bm}
\usepackage{soul}
\usepackage{float}
\usepackage{xcolor}

\begin{document}
{\noindent \Large \textbf{Deep Ultraviolet Generation in a qBIC Hafnia Metasurface}}

\medskip
\noindent David J. Grafinger$^{1, \dagger}$, Albert Mathew$^{2, ^\dagger}$, Piyush Jangid$^2$, Wenqi Zhu$^3$, Aditi Singh$^{2, \ddagger}$, \\ Luca Carletti$^4$, Amit Agrawal$^5$, Martin Schultze$^1$, Sergey Kruk$^{2,6}$, Marcus Ossiander$^{1,7, *}$

\medskip
{\noindent \small
$^1$Institute of Experimental Physics, Graz University of Technology, Graz, Austria\\
$^2$Nonlinear Physics Centre, Research School of Physics, The Australian National University, Canberra, Australia\\
$^3$National Institute of Standards and Technology, Gaithersburg, USA\\
$^4$Department of Information Engineering, University of Brescia, Brescia, Italy\\
$^5$Department of Engineering, University of Cambridge, Cambridge, UK\\
$^6$Photonics Laboratory, Physics Unit, Tampere University, Tampere, FI-33014  Finland\\
$^7$John A. Paulson School of Engineering and Applied Sciences, Harvard University, Cambridge, USA\\
$^\dagger$ contributed equally.\\
$^\ddagger$ present address: Department of Microtechnology and Nanoscience, Chalmers University of Technology, Göteborg, Sweden\\
$^*$marcus.ossiander@tugraz.at}

\onehalfspacing

\begin{abstract}
Nonlinear frequency conversion into the deep-ultraviolet is crucial for compact coherent light sources in a spectral region where conventional laser gain media remain scarce. Here, we design, fabricate, and characterize a hafnia metasurface supporting a gradient of quasi-bound state in the continuum resonances spanning wavelengths from 870 to \qty{1045}{nm}, allowing intrinsic fabrication- and material-deviation compensation and deep-ultraviolet generation from the output of a range of the most common ultrafast lasers. 
In our experiments, on resonance, the metasurface enhances fifth-harmonic generation from 1030 to \qty{206}{nm} by a factor of $8\times10^5$ with respect to a reference film up to the damage threshold of unpatterned hafnia. The enhancement is achieved via two mechanisms: resonant response at the pump wavelength associated with the bound states in the continuum and spatial overlap inside the metasurface of the excitation and the harmonics frequencies. This research highlights nanostructured wide-bandgap dielectrics such as hafnia as a promising platform for resonantly enhanced nonlinear frequency conversion into the deep ultraviolet.
\end{abstract}

\section{Introduction}

Nonlinear frequency conversion has become an integral component of industrial and scientific technology, unlocking coherent radiation in spectral regions inaccessible to conventional laser media. In the deep-UV spectrum (DUV, 100 to \qty{300}{nm}), such systems are essential in lithography, spectroscopy, and microscopy \cite{kang_deep-ultraviolet_2022}. Solids, owing to their density, are attractive for nonlinear frequency conversion; however, increasing absorption towards short DUV wavelengths renders most solids opaque. Additionally, transparent materials often possess low nonlinear susceptibilities in the visible and near-infrared spectrum; thus, nonlinear frequency conversion requires high incident electric field strengths and often amplified laser systems. 

Resonant metasurfaces offer a promising alternative to bulk solids. They enhance the electric field of incoming light and compensate for the intrinsically weak nonlinear responses. Their ultrathin geometry can minimize absorption losses compared to bulk materials and often allows operation without delicate phase-matching techniques. Their structural tunability and various exploitable enhancement mechanisms, including plasmonic \cite{han_high-harmonic_2016}, Mie \cite{melik-gaykazyan_selective_2018}, and guided-mode resonances \cite{zhao_efficient_2023}, allow adapting these devices to different nonlinearities, laser sources, and applications. Examples include (high-) harmonic generation \cite{liu_enhanced_2018}, difference frequency generation \cite{vabishchevich_nonlinear_2023}, quantum light generation \cite{solntsev_metasurfaces_2021}, and their combination with wavefront engineering \cite{tseng_vacuum_2022}. Among the available concepts, bound states in the continuum (BICs) \cite{marinica_bound_2008, hsu_bound_2016, koshelev_meta-optics_2019} offer, in theory, exceptionally strong field enhancement due to their non-radiative nature and connected vanishing linewidths, a fact that renders true BICs experimentally inaccessible. The latter is remedied by quasi-BICs (qBICs), in which perturbations introduce controlled radiative coupling. The resulting tunable resonance linewidth makes them particularly attractive for nonlinear optics \cite{koshelev_asymmetric_2018, azzam_photonic_2021}.

The most widely used qBIC resonances originate from symmetry-protected BICs, modes occurring in periodic photonic structures where coupling to normally incident free-space radiation is forbidden by symmetry. These modes are accessed by introducing a controlled perturbation that breaks the protecting symmetry \cite{koshelev_asymmetric_2018, tonkaev_unconventional_2025, zograf_high-harmonic_2022, sun_efficient_2025}. While this is commonly achieved through geometric symmetry breaking, alternative design strategies have also been demonstrated, including the use of group theory to engineer degenerate qBIC pairs \cite{doiron_realizing_2022} and the realization of qBICs in isolated subwavelength resonators without relying on periodic lattices \cite{koshelev_subwavelength_2020, zalogina_high-harmonic_2023}.

Beyond silicon as a nonlinear material, experimental qBIC realizations have largely been limited to second-harmonic generation \cite{anthur_continuous_2020, fedotova_second-harmonic_2020, muhammad_second_2025}, and investigations of qBIC-enhanced higher-order nonlinear processes remain comparatively scarce \cite{zalogina_high-harmonic_2023, tonkaev_observation_2023, tonkaev_nonlinear_2024}. This holds even though wide-bandgap materials are an attractive platform for nonlinear ultraviolet generation due to their transparency for driving lasers in the visible and near-infrared, high threshold for multi-photon absorption, and their increased stability under high excitation intensities \cite{liu_enhanced_2018}. Theoretical predictions suggest that the electronic structure of wide-bandgap materials like hafnia (\ch{HfO2}), silicon nitride (\ch{Si3N4}), and aluminum nitride (\ch{AlN}) can facilitate high-harmonic generation through intra- and interband transitions \cite{mathew_first-principles_2024}. \ch{HfO2} combines these characteristics with a high refractive index, a predicted fifth-order nonlinear susceptibility considerably exceeding that of fused silica \cite{zuber_third_2023}, and nanofabricability via atomic-layer deposition, making it promising for nanophotonically enhanced higher-order nonlinear frequency conversion. 

Here, we exploit these characteristics within a \ch{HfO2} metasurface for deep-ultraviolet generation in which qBIC resonances tailored to the gain bandwidth of the most common femtosecond-laser media enhance the conversion of light from 1030 to \qty{206}{nm} via perturbative fifth-harmonic generation by almost a factor of $10^6$ relative to an unstructured reference.

\section{Results and Discussion}

\subsection{Resonance Design}

\begin{figure}[tb]
 \centering
 \includegraphics[width=\linewidth]{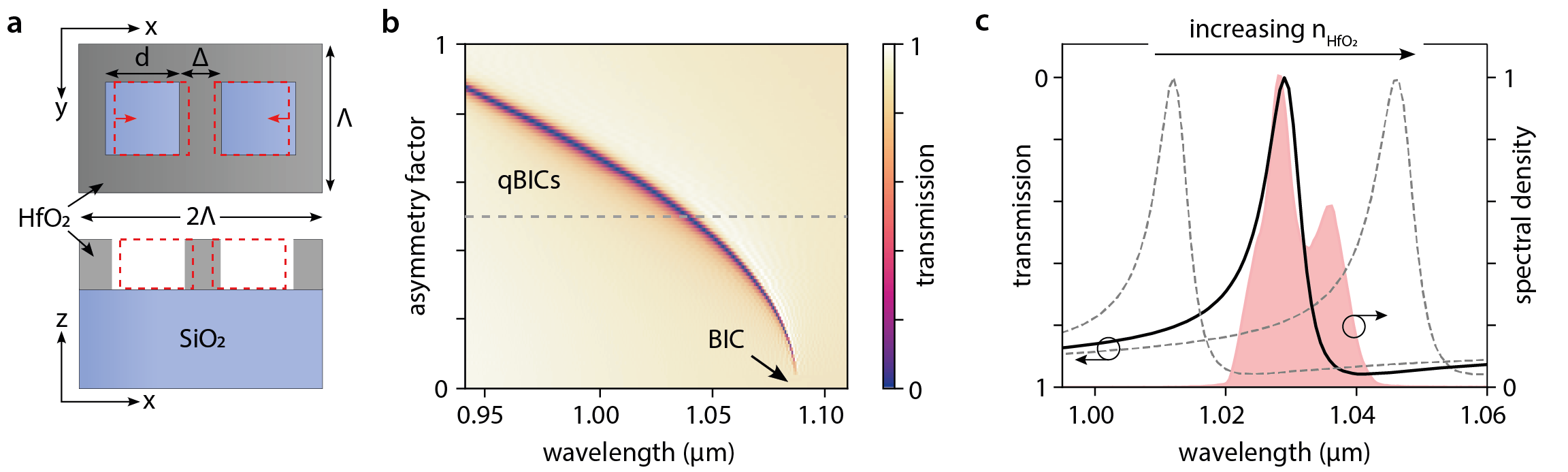}
\caption{\textbf{Design and simulation of the quasi-bound state in the continuum (qBIC) resonance.} (a) Unit cell schematic visualizing the exploited symmetry perturbation (red dashed lines). (b) Asymmetry-factor-dependent metasurface transmission spectrum, showing the perturbation-dependent broadening of the qBIC resonance. (c) Metasurface transmission spectrum (black and grey lines) for a constant asymmetry factor of 0.5 (grey dashed line in (b)) and increasing $n_{\ch{HfO2}}$ compared to the excitation laser spectrum (red area).}
\label{fig:asymmetry_bic}
\end{figure}

A square array (unit cell $\Lambda \times \Lambda$) of cuboid holes (cross section $d\times d$) in a high-refractive-index thin film supports a symmetry-protected BIC resonance that remains decoupled from incident radiation. Doubling the unit cell size along the x-direction yields a rectangular array ($2\Lambda \times \Lambda$) of cuboid hole pairs, and varying the distance $\Delta$ between each hole pair (Fig.~\ref{fig:asymmetry_bic}a) breaks the $\Lambda$-translation symmetry, yielding a qBIC resonance. The asymmetry factor $\alpha$, defined by $\Delta = (\Lambda-d)\cdot(1-\alpha)$, controls the symmetry perturbation and thus the resonance's coupling strength to external radiation and its bandwidth (Fig.~\ref{fig:asymmetry_bic}b). This symmetry-breaking choice allows enhancing the electric field in the nonlinear material \cite{vincenti_high-_2024}. We consider y-polarized light incident along the z-direction throughout the paper.

To realize such a qBIC resonance at near-infrared wavelengths, we consider air holes ($n_{\text{air}}=1.0$) in a \qty{500}{nm} thick hafnia thin film ($n_{\ch{HfO2}}=2.06$)\cite{franta_universal_2015} on a fused silica substrate ($n_{\text{SiO}_2}=1.45$)\cite{franta_optical_2016}. Efficiently using resonant field enhancement for nonlinear frequency conversion requires matching the qBIC resonance to the wavelength and spectral width of the driving laser. Therefore, we choose $\Lambda = \qty{296}{nm}$ and $d=\qty{148}{nm}$ to tune the qBIC resonance position in the vicinity of our exciting laser pulses' central vacuum wavelength (\qty{1030}{nm}) and $\alpha=0.5$ to match their spectral width (Fig.~\ref{fig:asymmetry_bic}b). The resulting resonance possesses a quality factor of 160 (Fig.~\ref{fig:asymmetry_bic}c), enhances the local electric field by up to a factor of 20 compared to an unpatterned hafnia film, and creates an electric field hot-spot that facilitates nonlinear light-matter interaction (Fig. \ref{fig:modal}a). Details of the numerical simulations are presented in the Supplementary Information.

\subsection{Nonlinear Upconversion Enhancement}

\begin{figure}[tb]
\centering
\includegraphics[width=\linewidth]{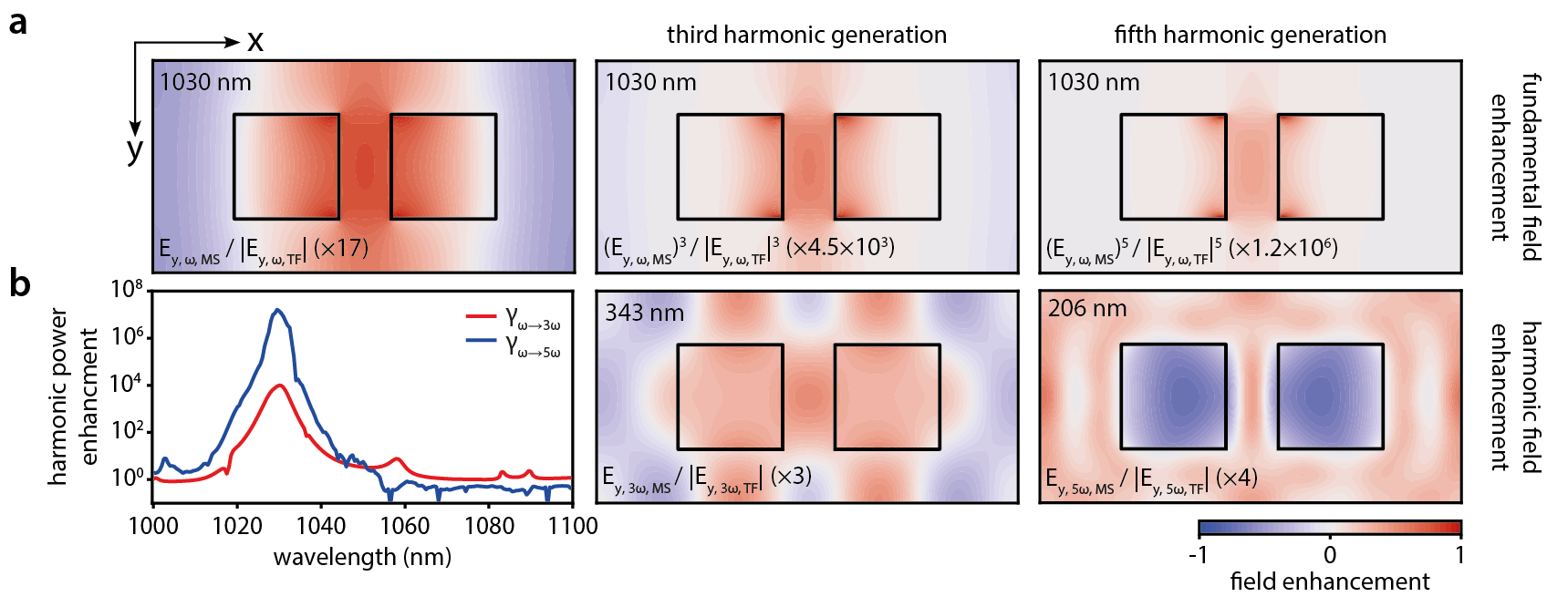}
\caption{\textbf{Modeled qBIC field and harmonic generation enhancement.} (a) Spatially resolved metasurface-enhanced (MS) electric field at the center of the \ch{HfO2} thin film in units of the field magnitude without the metasurface (TF) at an incident wavelength of $\lambda_{\omega} = 1030$ nm and at the third and fifth harmonic frequencies. Note that the fundamental field enhancement reaches up to a factor of 20 in other \ch{HfO2} depths. (b) Expected spectrally resolved enhancement of the generated third harmonic ($\gamma_{\omega \rightarrow 3\omega}$, red) and fifth harmonic ($\gamma_{\omega \rightarrow 5\omega}$, blue) power compared to the power generated by an unpatterned thin film calculated from the three-dimensional field distributions and Eq.~\ref{eq_enhance}.}
\label{fig:modal}
\end{figure}

Amorphous materials (here, hafnia) have bulk nonlinearities of only odd orders. Therefore, we examine third-harmonic generation (at \qty{343}{nm}) and fifth-harmonic generation (at \qty{206}{nm}). Generally, many tensor elements of the nonlinear susceptibility (e.g., $\chi^{(3)}_{ijkl}$, $  \chi^{(5)}_{ijklmo}$, with $i$, $j$, $k$, $l$, $m$, $o$ $\in \{x$, $y$, $z\})$ can generate harmonic radiation that must be coherently added, and that can be polarized differently compared to the incident polarization. However, symmetry in isotropic media forces nonlinear tensor elements $\chi^{(3)}_{ijkl}, \chi^{(5)}_{ijklmo}$ with an odd number of x, y, or z indices to vanish; i.e., these media can only generate outgoing harmonic polarization components that are present in the incident fundamental light. Furthermore, our numerical modelling predicts that the resonantly enhanced fundamental electric field is dominated by its y-polarized components. Thus, below, we concentrate on effects driven by $\chi^{(3)}_{yyyy}$ and $\chi^{(5)}_{yyyyyy}$. 

Energy can only be transferred from the incident fundamental frequency ($\omega$) to nonlinearly generated light at other frequencies ($N\omega$) if the spatial profiles of the incident and generated modes match in our nanostructure, which is quantified by the frequency-dependent nonlinear overlap of the electric fields \cite{carletti_enhanced_2015}
\begin{equation}
\zeta_{\omega \rightarrow N\omega} = \frac{\left| \int_{V_{\ch{HfO2}}} (E_{y,\, \omega})^N (E_{y, \,N\omega})^* \, dV \right|}{\sqrt{\int_{V_{\ch{HfO2}}} \left| (E_{y,\, \omega})^N \right|^2 \, dV} \sqrt{\int_{V_{\ch{HfO2}}} \left| E_{y,\, N\omega} \right|^2 \, dV}}.
\end{equation}
Here, $E_{y,\, \omega}$ denotes the y-component of the electric field in our hafnia metasurface excited by a y-polarized incident plane wave at the fundamental frequency. $E_{y,\, N\omega}$ denotes the y-component of the electric field that would create a y-polarized outgoing plane wave at the $N$th harmonic frequency. Focusing on the hafnia in our sample, we integrate only over its volume $V_{\ch{HfO2}}$. 

Given a finite spatial overlap, resonant metasurfaces amplify nonlinear frequency conversion by enhancing the incident electric field and thus the nonlinear polarization in the active medium. Furthermore, they influence how nonlinear polarization is extracted by changing the density of states at the harmonic frequencies. Both effects can be quantified by the volume-averaged intensity enhancement
\begin{equation}
Q _{\omega}= \frac{1}{V_{{\ch{HfO2}}}}\int_{V_{{\ch{HfO2}}}} \frac{|E_{y, \, \omega}|^2}{|E_{y,\, \omega, \,\text{ref}}|^2}\, dV
\end{equation}
in the active medium compared to the magnitude $|E_{y,\, \omega , \, \text{ref}}|$ of the incident/outgoing plane waves.

To elucidate the source of the enhancement, we calculate the spatial overlap and volume-averaged intensity enhancement via linear, numerical simulations (see Supplementary Information). To obtain an experimentally robust observable, we gauge the relative nonlinear power generated by the qBIC-engineered metasurface (MS) against the power generated by an unpatterned thin film (TF):
\begin{equation}
\gamma_{\omega \rightarrow N\omega} = \left( \frac{Q_{\omega,\, \text{MS}}}{Q_{\omega,\, \text{TF}}} \right)^N \times \left( \frac{Q_{N\omega,\, \text{MS}}}{Q_{N\omega,\, \text{TF}}} \right) \times \left( \frac{\zeta_{\omega \rightarrow N\omega,\, \text{MS}}}{\zeta_{\omega \rightarrow N\omega, \, \text{TF}}} \right)^2
\label{eq_enhance}
\end{equation}
Figure \ref{fig:modal}b displays the modeled power enhancement factors and suggests a maximum third-harmonic enhancement of $\sim1 \times 10^4$ and a maximum fifth-harmonic enhancement of $\sim 2 \times 10^7$. Figure \ref{fig:modal}a shows the spatially resolved fundamental and harmonic electric field enhancements achieved by the metasurface over the unpatterned thin film, as well as the third and fifth powers of the fundamental field enhancement. Comparing their magnitudes establishes that fundamental field enhancement dominates the expected harmonic generation, which is focused to the \ch{HfO2} volume between the metasurface voids.

\subsection{Gradient Metasurface Design, Fabrication, and Linear Optical Characterization}

\begin{figure}[tb]
\centering
\includegraphics[width=0.40\linewidth]{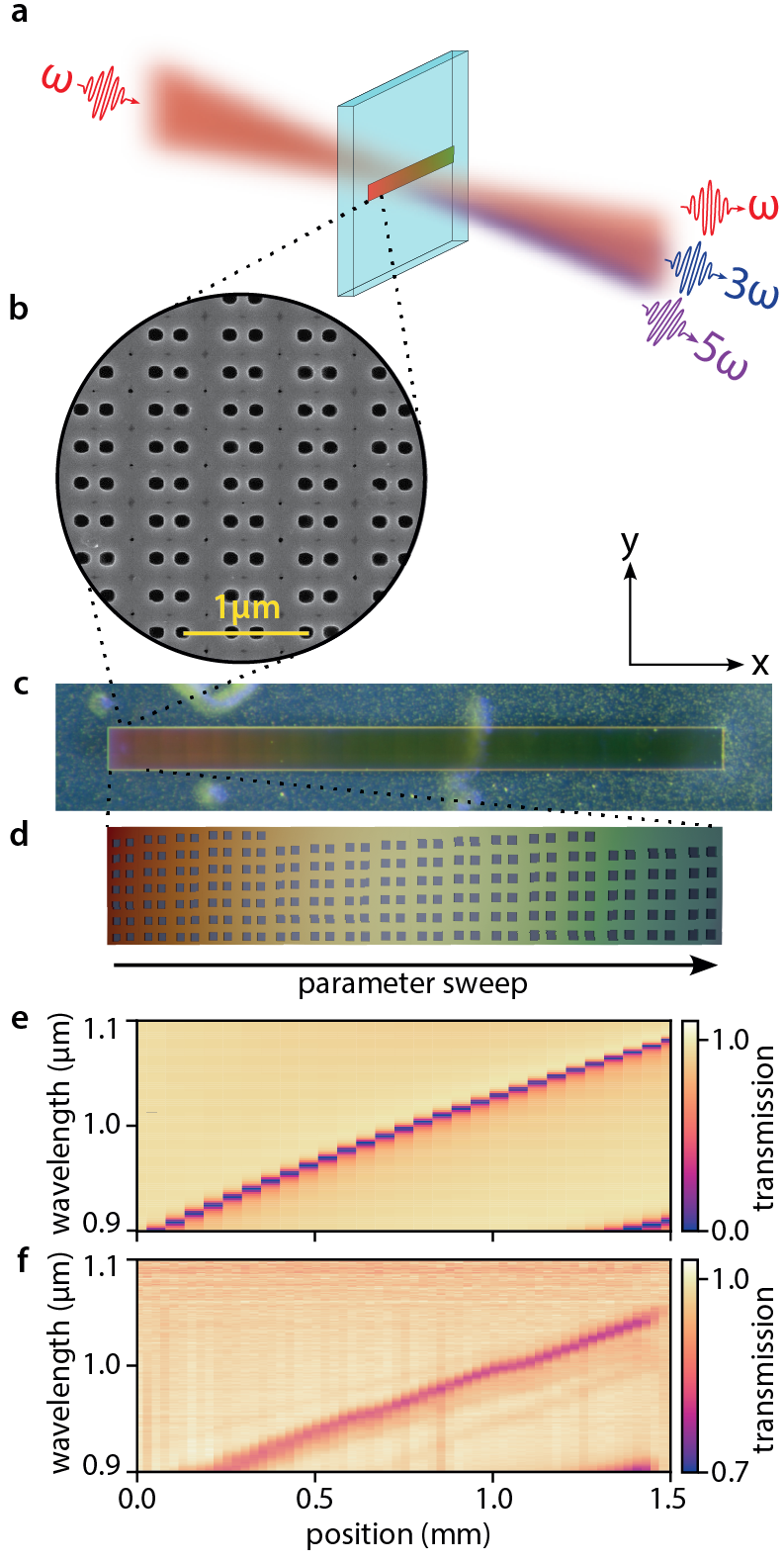}
\caption{\textbf{Gradient metasurface hosting multiple qBIC resonances.} (a) Conceptual drawing of the sample and experiment. (b) Scanning electron micrograph of several unit cells. (c) Microscope image of one whole gradient metasurface. (d) Scheme of the gradient metasurface assembly. (e) Modeled spatially dependent metasurface transmission spectrum. (f) Measured spatially dependent transmission spectrum of a fabricated sample.}
\label{fig:bic_schematic}
\end{figure}

At \qty{1030}{nm} wavelength, the refractive index of \ch{HfO2} thin films varies from 1.88 \cite{al-kuhaili_optical_2004} to 2.06 \cite{lapteva_influence_2021} depending on the deposition technique and process parameters, which substantially shifts the qBIC resonance (see Fig.~\ref{fig:asymmetry_bic}c). Resonance-gradient metasurfaces \cite{jangid_spectral_2024} provide a practical way to design metasurfaces with narrow resonances over extended spectral bands. To compensate for the influence of such fabrication deviations, we design such a gradient metasurface by introducing a parameter $c$ that scales $d=148\text{ nm}-2c $ and $\Lambda=296\text{ nm}+c$. Continuously varying $c$ from $-20$ nm to $10$ nm over a length of \qty{1.5}{mm} along the x-axis covers resonance wavelengths from \qty{900}{nm} to \qty{1080}{nm} (Fig.~\ref{fig:bic_schematic}d, e).

The $\qty{1.5}{mm}\times\qty{0.1}{mm}$ large design was manufactured using electron-beam lithography, atomic-layer deposition (ALD) of \ch{HfO2}, and subsequent argon milling to reveal and remove the resist pillars defining the holes (see Supplementary Information). Fig.~\ref{fig:bic_schematic}b shows a scanning electron micrograph of the resulting metasurface. The resonance gradient is well visible in a light microscopy image of the full device (Fig.~\ref{fig:bic_schematic}c) and in its spatially and spectrally resolved linear transmission (Fig.~\ref{fig:bic_schematic}f, Fig.~\ref{fig:xsweep}a). The realized qBIC resonances span wavelengths from \qty{870}{nm} to \qty{1045}{nm}, i.e., they are blue-shifted by $\sim$\qty{30}{nm} compared to the numerical prediction (compare Figs.~\ref{fig:bic_schematic}e, f). Nonetheless, because they reproduce the designed geometry-dependent wavelength shifting, they still resonate at \qty{1030}{nm} wavelength, substantiating the gradient metasurface's utility. An experimental full-width at half-maximum (FWHM) resonance linewidth of $\sim$\qty{13}{nm} suggests a lower limit for the experimental quality factor of $\sim 80$ (neglecting broadening by the resonance gradient) and efficient field enhancement in the hafnia layer. 

\subsection{Nonlinear Metasurface Characterization}

\begin{figure}[tb]
\centering
\includegraphics[width=0.45\linewidth]{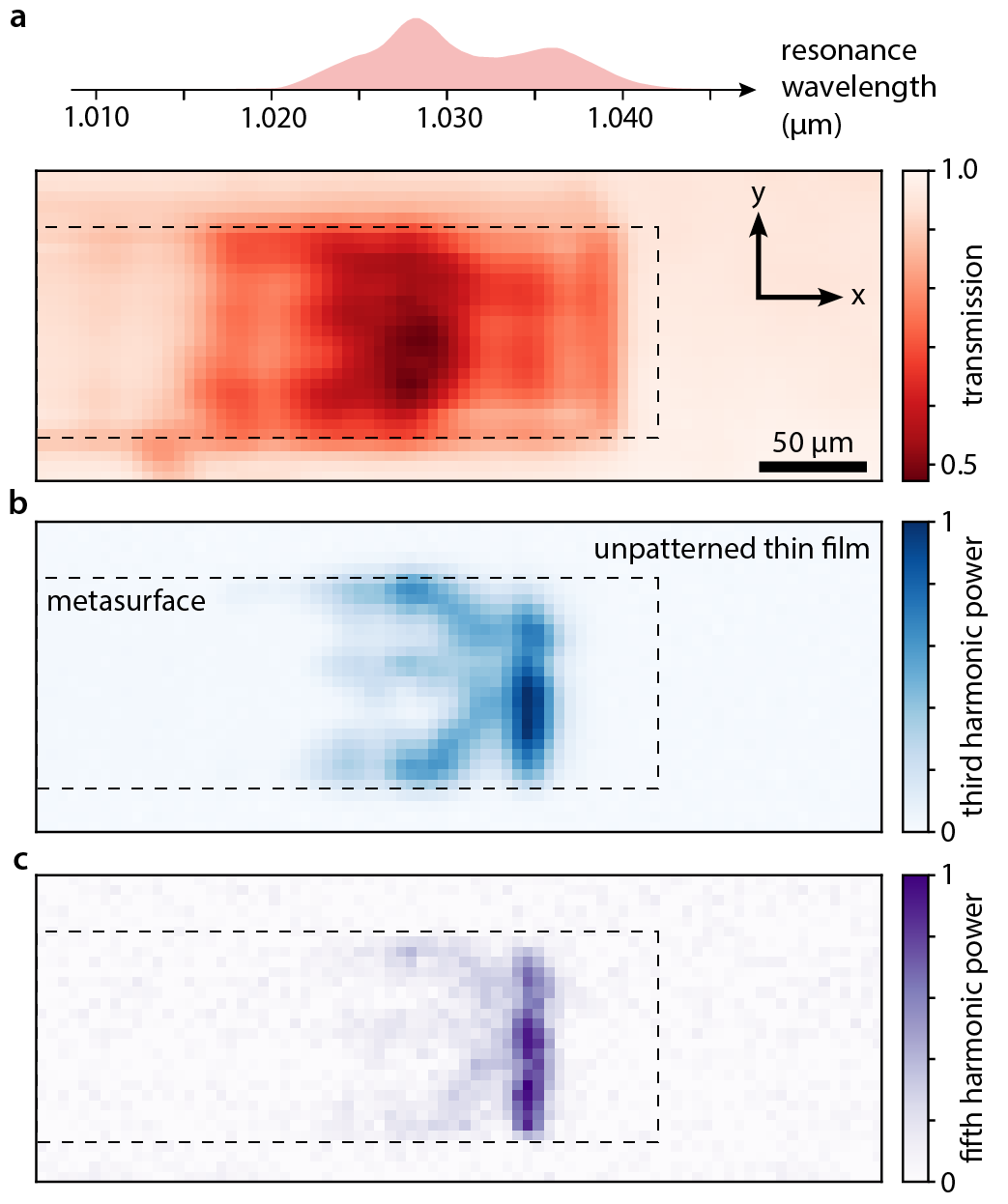}
\caption{\textbf{Spatial investigation of the gradient metasurface.} (a) Spatially resolved transmission scan. The dashed line marks the metasurface area. The top panel maps the spatial position on the gradient metasurface to its local resonance wavelength (compare with Fig.~\ref{fig:bic_schematic}f) and shows our laser's spectrum (red area) for reference. (b) Spatially resolved generated third-harmonic power. (c) Spatially resolved generated fifth-harmonic power. The scale bar is valid for all panels.}
\label{fig:xsweep}
\end{figure}

To characterize the metasurface's nonlinear performance, we pumped using y-polarized, $\sim$\qty{160}{fs}-long laser pulses arriving at a repetition rate of \qty{201.6}{kHz} and centered at \qty{1030}{nm} wavelength. A lens weakly focused the pulses to limit the illuminated metasurface area and transverse wavevector components, resulting in a spot size of \qty{45}{\micro m} (1/$e^2$ intensity diameter) on the sample (Fig.~\ref{fig:bic_schematic}a). 

We first recorded the spatially resolved transmission of our pump laser through the metasurface (Fig.~\ref{fig:xsweep}a) to identify the metasurface area best matching the fundamental laser wavelength. At the optimized position, more than $50$\% of the incident light couples to the resonance, verifying good spectral, spatial, polarization, and wavevector alignment. A commercial grating spectrometer after a bandpass filter ($343 \pm $\qty{10}{nm}) was used to detect generated third-harmonic radiation. A grating for spectral dispersion and a near-infrared-blind photomultiplier tube detected fifth-harmonic radiation. The Supplementary Information details the measurement and detection setup.

The spatially resolved generated harmonic signals (Fig.~\ref{fig:xsweep}b, c) show pronounced maxima at the same position and low harmonic radiation generated by the unpatterned surroundings, verifying that the metasurface efficiently enhances the incident laser field. Notably, the nonlinear maximum's position is shifted by approximately \qty{50}{\micro m} (towards a region of the metasurface designed to resonate at larger wavelengths) compared to the global transmission minimum. This shift suggests that aligning the metasurface to the center of our fundamental laser spectrum's double-peak structure (which comprises two peaks with $\sim$\qty{6}{nm} FWHM and a peak-to-peak distance of $\sim$\qty{8}{nm}, see Fig.~\ref{fig:xsweep}a) allows sum-frequency generation from both peaks that is more efficient than harmonic generation of the dominating peak alone.


\begin{figure}[tb]
\centering
\includegraphics[width=0.45\linewidth]{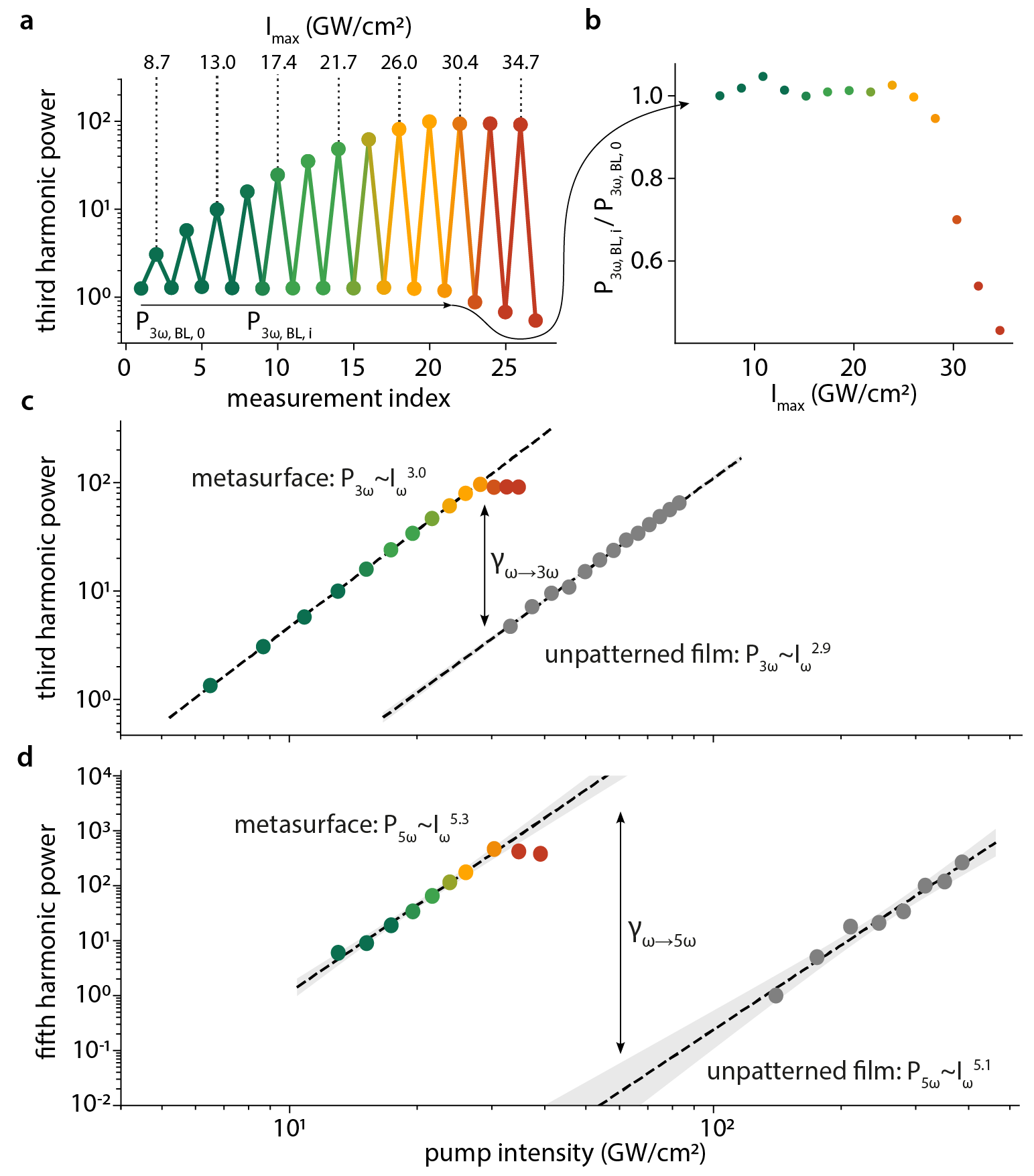}
\caption{\textbf{Fundamental intensity dependence of the harmonic power generated by the qBIC metasurface.} (a) Baseline monitoring approach indicating the onset of irreversible damage. We measure the generated third-harmonic power at the same low fundamental intensity after incremental increases of the excitation intensity. (b) Relative power of the baseline (BL) measurements after incremental increases of the excitation intensity. (c) Measured incident-fundamental-laser-intensity-dependence of the generated third-harmonic power. (d) Measured intensity dependence of the generated fifth-harmonic power.}
\label{fig:powersweep}
\end{figure}

\begin{table}[tb]
\centering
\caption{Comparable qBIC-enhanced third harmonic generation results}
\resizebox{\textwidth}{!}{
\begin{tabular}{@{}ccccccc@{}}
\toprule
Material & Fundamental (nm) & \begin{tabular}[c]{@{}c@{}}Pulse \\ Duration (fs)\end{tabular} & Rep.-Rate (kHz) & \begin{tabular}[c]{@{}c@{}} Saturation\textsuperscript{\emph{a}} (GW/cm$^2$)\end{tabular} & \begin{tabular}[c]{@{}c@{}}Conversion \\ Efficiency\end{tabular} & Reference \\
\midrule
Si on \ch{SiO2} & $\sim$1345 & 200 & 80000 & $\sim$1.5& $\sim$$10^{-5}$&
\cite{xu_dynamic_2019}\\
Si on \ch{SiO2} & 1539 & 200 & 200 & 5.85& $\sim$$10^{-5}$&
\cite{liu_polarization-independent_2025}\\
\ch{MAPbBr3} on \ch{SiO2}& 2600-4000 & 5760 & 5140 & <1 & - &
\cite{tonkaev_observation_2023}\\
 hBN on \ch{SiO2}& 1400-1700 & 575 & 5140 & $\sim$10 & $\sim$$10^{-6}$ &
 \cite{tonkaev_nonlinear_2024}\\
Si membrane & 3850-4050 & 800 & 1490 & $\sim$6.5& $5\cdot 10^{-8}$ &
\cite{tonkaev_unconventional_2025} \\
 c-Si on \ch{Al2O3}& 710-920& 70& 80000& $\sim$15& $5.2\cdot 10^{-8}$&
 \cite{abdelraouf_modal_2024}\\
a-Si on \ch{SiO2} & 1400-1750 & 5000 & 5140 & $\sim$3& - &
\cite{tonkaev_even-order_2024} \\
Si on \ch{Al2O3}& 3400-4000 & 2000 & 5140 & $\sim$1\textsuperscript{\emph{b}}& - &
\cite{zograf_high-harmonic_2022} \\
Si on \ch{SiO2}& 1370-1470& 200& 80000& $\sim$2& $\sim$10$^{-6}$&
\cite{koshelev_nonlinear_2019}\\
\ch{HfO2} on \ch{SiO2} & 1030 & $\sim$160 & 201.6 & $\sim$28& $\sim10^{-6}$&
this work\\
\bottomrule
\end{tabular}}
\textsuperscript{\emph{a}} lowest excitation intensity at which deviations from perturbative scaling are observed \textsuperscript{\emph{b}} used considerably higher intensities for the observation of higher harmonics ($\sim$30~GW/cm$^2$) 
\label{tab:THG_comparison}
\end{table}

Fig.~\ref{fig:powersweep} displays the power-scaling of the generated third and fifth harmonic output powers, which monotonously increase up to excitation intensities of $\sim 28 \text{ GW/cm}^2$ (\qty{36}{\micro J} incident pulse energy, \qty{7.2}{mW} average incident power), considerably above the saturation thresholds reported for qBIC resonances realized using other materials, see Table \ref{tab:THG_comparison}. To distinguish saturation by irreversible damage or by reversible deviations from perturbative scaling, we used sister metasurfaces (manufactured on the same substrate), increased the pump intensity incrementally and, after each increase, returned to a fixed baseline power (Fig.~\ref{fig:powersweep}a). Any irreversible degradation of the resonant structure manifests in a changed baseline, which we observe concurrently with the onset of saturation (Fig.~\ref{fig:powersweep}b). The peak incident intensity when damage occurs scaled by the intensity enhancement ($I_\text{LIDT}\approx 2.2 \text{ TW/cm}^2$, estimated from the maximum theoretical intensity enhancement scaled by the ratio of the measured to the theoretical quality factor) coincides with the reported damage threshold of bulk \ch{HfO2} ($2-4 \text{ TW/cm}^2$, \cite{gallais_laser-induced_2014}).
Thus, the qBIC metasurface enhances nonlinear frequency generation without negative effects on the \ch{HfO2}'s robustness and without saturation before material damage.


To extract $\gamma_{\omega \rightarrow N\omega}^{\text{exp}}$ from our measurements, Figs.~\ref{fig:powersweep}c,d compare the fundamental-intensity-dependent harmonic power generated at the best metasurface position to an unpatterned region of the hafnia thin film.
For the third harmonic, the log-log representation yields slopes of $2.96 \pm 0.03$ (for the metasurface) and $2.92 \pm 0.11$ (for the unpatterned film, uncertainties denote 95\% confidence).
For the fifth harmonic, we find slopes of $5.27 \pm 0.51$ (for the metasurface) and $5.12 \pm 0.82$ (for the unpatterned film). 
Because both harmonics scale consistently with perturbative nonlinear theory $P_{N\omega, \text{ MS}}\propto I_{\omega, \text{ inc}}^{N}$ (where $I_{\omega, \text{ inc}}$ is the incident intensity, $P_{N\omega, \text{ MS}}$ is the generated harmonic power, and $N$ is the order of the observed harmonic process), we can unambiguously determine the power enhancement provided by the qBIC resonance.
At equal incident intensity, it enhances the third-harmonic yield by a factor of $\gamma_{\omega \rightarrow 3\omega}^{\text{exp}} = 37\pm2$ relative to the unpatterned area, reaching a $\sim 10^{-6}$ conversion efficiency (estimated using the quantum efficiency of our detection scheme), on par with published qBIC-related studies, see Table~\ref{tab:THG_comparison}.
The metasurface enhances the generated fifth harmonic signal by a factor of $\gamma_{\omega \rightarrow 5\omega}^{\text{exp}} = 8.2^{+6.2}_{-3.6}\cdot 10^5$ with respect to the unpatterned film, and, to our knowledge, surpasses all previously reported fifth-harmonic generation enhancement factors. A comparison with related studies is provided in Table~\ref{tab:5HG_enhancement}. 

\begin{table}[tb]
\centering
\caption{Comparable metasurface-enhanced fifth harmonic generation results}
\label{tab:5HG_enhancement}
\resizebox{\textwidth}{!}{
\begin{tabular}{ccccccc}
\toprule
Material & Enhancement Mechanism & Fundamental (nm) & Pulse Duration (fs) & Rep. Rate (kHz) & Enhancement Factor & Reference \\\midrule
\ch{GaP} on \ch{SiO2} on \ch{Al2O3} &Mie& 3959& 200& 0.5& -\textsuperscript{\emph{a}}& \cite{shcherbakov_generation_2021}\\
AlGaAs on \ch{Al2O3} on ITO on \ch{SiO2} &qBIC& 3300-4100& 522& 5140& -\textsuperscript{\emph{a,b}}&\cite{zalogina_high-harmonic_2023}\\
Ge on \ch{CaF2} &Mie& 2500-4200& 3990& 5140& -\textsuperscript{\emph{a}}&\cite{jangid_spectral_2024}\\
Si membrane &qBIC& 3850-4050& 800& 1490& 7& \cite{tonkaev_unconventional_2025}\\
Si on \ch{Al2O3} &EIT& 2320& 70& 1& 10-100\textsuperscript{\emph{c}}& \cite{liu_enhanced_2018}\\
\ch{MAPbBr3} on \ch{SiO2} &qBIC and GMR& 2750-3100& 5760& 5140& $\sim$100& \cite{tonkaev_observation_2023}\\ 
\ch{HfO2} on \ch{SiO2} &qBIC& 1030& $\sim$160& 201.6& $8\times 10^5$&this work\\ \bottomrule 
\end{tabular}
}
\textsuperscript{\emph{a}} no harmonics detected from substrate \textsuperscript{\emph{b}} theoretical prediction of 10$^7$ \textsuperscript{\emph{c}} substantial saturation \\ 
Abbreviations: EIT = electromagnetically induced transparency, GMR = guided mode resonance.
\end{table}

Our sample achieves 4\% of the theoretically predicted $\gamma_{\omega \rightarrow 5\omega}^{\text{exp}}$,
which suggests its achieved fundamental intensity enhancement reaches $\sim 53$ \% of the predicted value and confirms the metasurface's and qBIC's quality. Surprisingly, we observe a larger discrepancy between simulated ($\gamma_{\omega \rightarrow 3\omega}^{\text{sim}} \approx 10^4$) and experimentally determined third order enhancement ($\gamma_{\omega \rightarrow 3\omega}^{\text{exp}} \approx 40$).

The difference is resolved by taking into account third harmonic generation in the thick \ch{SiO2} substrate, which we measured generates a third-harmonic power comparable to that of unpatterned \ch{HfO2}/\ch{SiO2}. While the substrate contribution is negligible compared to the metasurface-generate third-harmonic power, it considerably increases the signal observed for the unpatterned reference. Thus, the reported $\gamma_{\omega \rightarrow 3\omega}^{\text{exp}}$ is only a conservative lower bound. Contrary, substrate-generated fifth harmonic does not influence the observed $\gamma_{\omega \rightarrow 5\omega}^{\text{exp}}$: first, the thick \ch{SiO2} substrate alone only generates $\sim 50$ \% of the fifth-harmonic power generated by the unpatterned \ch{HfO2}/\ch{SiO2} sample, and second, the \qty{500}{nm}-thick \ch{HfO2} layer ($\kappa = 0.154$, \cite{franta_universal_2015}) absorbs 99 \% of the substrate-generated power. See the Supplementary Information for details.

\section{Conclusion}
We designed, fabricated, and characterized a \ch{HfO2} metasurface emitting DUV light via fifth harmonic generation. The fifth harmonic generation was enhanced via (i) qBIC resonances at the wavelength of the excitation fixed-wavelength laser around 1030 nm and (ii) spatial overlap of the contributing wavelengths within the resonant nanostructure. To ensure the alignment of the metasurface resonant wavelength with the laser fixed-wavelength output, we implemented a gradient design in which the resonant wavelength of the metasurface changes with its coordinate adiabatically between 870 and 1045 nm. We predicted theoretically exceptional fifth-harmonic enhancement on the order of $10^7$ compared to an unpatterned thin film, and we measured an enhancement on the order of $8\times 10^5$. The demonstrated enhancement provides a step toward efficient frequency conversion into the DUV using nanostructured solids and highlights wide-bandgap dielectrics such as hafnia as a promising material platform for compact tabletop and integrated coherent light sources in a part of the short-wavelength spectrum where conventional laser gain media remain scarce.

\section{Supplementary Information}
\subsection{Simulation}
Numerical simulations of the \ch{HfO2} metasurface were performed using finite-difference time-domain simulations (FDTD, Tidy3D, Fig. \ref{fig:asymmetry_bic}, Fig. \ref{fig:modal}a) and the finite element method (FEM, Electromagnetic Waves, Frequency Domain interface, COMSOL Multiphysics, Fig. \ref{fig:modal}b, Fig. \ref{fig:bic_schematic}e). In all simulations, one unit cell of the metasurface was excited using a y-polarized plane wave, periodic boundary conditions were applied in the x- and y-directions, and perfectly matched layers were applied in the z-direction.

\subsection{Fabrication}
The hafnia metasurface is fabricated via a Damascene-like template-inversion process. First, a \qty{500}{\micro m}-thick fused silica substrate is sequentially coated with a thin hexamethyldisilazane adhesion layer, a \qty{500}{nm}-thick positive electron-beam resist (ZEP 520A), and a thin water-based anti-charging conductive polymer (AR-PC 5094). The hole-pair array pattern is written by electron-beam lithography (100~kV accelerating voltage, \qty{1.0}{nA} beam current). After stripping the conductive layer, the resist is developed in hexyl acetate for \qty{2}{min}, followed by a \qty{30}{s} isopropyl alcohol rinse, yielding an array of resist pillar-pairs on the substrate. Next, \ch{HfO2} is conformally deposited over the resist pillars via low-temperature ALD  (growth rate $\approx 0.13~\mathrm{nm/cycle}$, nominal thickness \qty{300}{nm}), filling the gaps between pillars and forming a quasi-planar surface. The excess \ch{HfO2} on top is subsequently etched back by argon ion milling to expose the tops of the resist pillars. Finally, the remaining resist pillars are removed in solvent, leaving behind a patterned \ch{HfO2} film with smooth, vertical air hole-pairs. 

\subsection{Experimental Setup}
The sample is characterized using y-polarized, $\sim$\qty{160}{fs}-long laser pulses centered around $\sim$\qty{1030}{nm} wavelength and arriving at a repetition rate of \qty{201.6}{kHz} from a commercial Yb:KGW laser (Light Conversion UAB, Pharos). Their pulse energy is attenuated using the laser's software and additional neutral density filters before a plano-convex lens focuses the pulses to a spot size of \qty{45}{\micro m} on the sample, which is moved by a three-axis nanopositioner (attocube systems GmbH, ECSx3030). Light emerging from the metasurface located on the exit face of the substrate is recollimated by a UV-grade plano-convex fused silica lens. Third-harmonic radiation is isolated from fundamental radiation by a bandpass filter ($343 \pm $\qty{10}{nm}) and detected by a grating spectrometer (Avenir Photonics GmbH \& Co. KG, ARIS). Fifth-harmonic radiation is dispersed away from fundamental radiation by a 3600~grooves/mm blazed holographic grating (Spectrum Scientific, Inc., 3600-250-025) and detected by an infrared-blind photomultiplier tube (Hamamatsu Photonics K.K., R943-02). Its output current was recorded using transimpedance amplification (FEMTO Messtechnik GmbH, DLPCA-200) and lock-in detection (Zurich Instruments AG, MFLI). Stray light contributions of third-harmonic radiation to the fifth-harmonic signal were quantified and subtracted by repeating all measurements with a bandpass filter ($343 \pm $\qty{10}{nm}).

\subsection*{Substrate Influence on $\gamma_{\omega \rightarrow N\omega}$}
When assuming coherent harmonic generation, the interference between the third and fifth harmonic generated in silica and hafnia can influence the emitted harmonic power. We calculate coherence lengths of 6.19 um and 1.12 um in fused silica 
($\tilde{n}_{\ch{SiO2}, \omega} = 2.063$,
$\tilde{n}_{\ch{SiO2}, 3\omega} = 2.191+0.001 i$,
$\tilde{n}_{\ch{SiO2}, 5\omega} = 2.798+0.154 i$, \cite{franta_universal_2015})
and 1.34 um and 0.14 um in hafnia
($\tilde{n}_{\ch{HfO2}, \omega} = 1.450$, 
$\tilde{n}_{\ch{HfO2}, 3\omega} = 1.478$, 
$\tilde{n}_{\ch{HfO2}, 5\omega} = 1.542$, \cite{franta_optical_2016})
for the third and fifth harmonic, respectively. Thin film and phase matching effects in the \ch{HfO2} film are captured by our nonlinear enhancement factor calculation.
For a single incident wavelength, short coherence lengths lead to an oscillatory dependence of the observed reference signals on the \ch{SiO2} substrate thickness. In our case, however, the extended bandwidth of the incident laser pulses averages out the oscillation in spectrally integrated measurements.

We observe that the bare \ch{SiO2} substrate produces 1.5 times more third harmonic signal than the unpatterned \ch{HfO2}/\ch{SiO2} stack. Reflections at the \ch{HfO2} interfaces and thin-film interference within the \ch{HfO2} suggest a ratio of 1.33, indicating a possibility that third harmonic radiation generated in the unpatterned \ch{HfO2} film consumes radiation generated in the \ch{SiO2} substrate. However, because the third harmonic coherence length in \ch{HfO2} exceeds its thickness, its minute influence maintains that the substrate contribution exceeds the unpatterned \ch{HfO2} film's contribution to the reference and that $\gamma_{\omega \rightarrow 3\omega}^{\text{exp}}$ presents a lower bound.

At equal conditions, the bare \ch{SiO2} substrate generates about 50\% of the fifth harmonic power generated by the unpatterned \ch{HfO2}/\ch{SiO2} stack. Fifth harmonic light generated in the substrate is absorbed strongly in the \ch{HfO2} film, which transmits only $\sim 1\%$ of the substrate contribution. Thus, substrate effects on $\gamma_{\omega \rightarrow 5\omega}^{\text{exp}}$ are small compared to the reported uncertainties.

\section*{Author Contributions}
A.M., P.J., A.S., and S.K. designed and pre-characterized the metasurface. 
W.Z. and A.A. fabricated the sample.
D.J.G. conducted the nonlinear experiments. 
D.J.G., M.S., and M.O. analyzed the experimental data.
D.J.G., A.M., L.C., and M.O. contributed to the numerical simulations.
M.S., S.K., and M.O. supervised the work.
D.J.G. wrote the manuscript with input from M.O. and S.K..
All authors discussed the current version of the manuscript.

\section*{Funding}
A.S. acknowledges a Future Research Talent scholarship from the Australian National University.
S.K. acknowledges the Research Council of Finland, Flagship for Photonics Research and Innovation (PREIN) decision number/2024/368650 and the PROFI decision number 365225. 
M.O. acknowledges funding by the Austrian Science Fund (FWF, Start Grant Y1525) and the European Union (grant agreement 101076933 EUVORAM). The views and opinions expressed are, however, those of the author(s) only and do not necessarily reflect those of the European Union or the European Research Council Executive Agency. For open access purposes, the authors have applied a CC BY public copyright license to any author-accepted manuscript version arising from this submission.  

\section*{Competing Interests}
The authors declare no competing interests.

\printbibliography
\end{document}